\documentclass[10pt,letterpaper,onecolumn]{article}
\usepackage[letterpaper,margin=1in]{geometry}
\usepackage[T1]{fontenc}
\usepackage{helvet} 

\usepackage{amsmath,amssymb,bm,graphicx,booktabs,array}
\usepackage{titlesec,caption,float,cite}
\usepackage[hidelinks]{hyperref}
\graphicspath{{figures/}}
\renewcommand{\normalsize}{\fontsize{10bp}{11.5bp}\selectfont}
\AtBeginDocument{\normalsize}
\titleformat{\section}{\normalfont\bfseries\fontsize{12bp}{14bp}\selectfont}{\thesection.}{0.35em}{}
\titleformat{\subsection}{\normalfont\bfseries\normalsize}{\thesubsection}{0.35em}{}
\titleformat{\subsubsection}{\normalfont\itshape\normalsize}{}{0pt}{}
\titlespacing*{\section}{0pt}{11.5bp}{0pt}
\titlespacing*{\subsection}{0pt}{5.75bp}{0pt}
\titlespacing*{\subsubsection}{0pt}{5.75bp}{0pt}
\DeclareCaptionFont{wordcaption}{\fontsize{9bp}{10.35bp}\selectfont}
\newcommand{\affil}[1]{\textsuperscript{#1}}
\newcommand{\backmatter}[2]{\par\vspace{11.5bp}\noindent\textbf{#1.} #2\par}

\let\originalbibliography\thebibliography
\renewcommand{\thebibliography}[1]{\originalbibliography{#1}\setlength{\itemsep}{0pt}\setlength{\parsep}{0pt}\normalsize}
\usepackage{hyperref}
\usepackage{ragged2e}
\begin{document}


{\centering
{\bfseries\fontsize{12bp}{14bp}\selectfont Inverse-scattering with angle-multiplexed measurements\par}
\vspace{11.5bp}

Siqi Yang\affil{1}, Mary E. Swartz\affil{2}, William Shawlot\affil{3}, Johann K. Eberhart\affil{2}, Shwetadwip Chowdhury\affil{1,*}\par

\vspace{11.5bp}

\makebox[\textwidth][c]{%
\begin{minipage}{0.75\textwidth}
\justifying
\setlength{\parindent}{0pt}

\begin{tabular}{@{}p{0.0cm}p{\dimexpr\linewidth-0.3cm\relax}@{}}
\affil{1} & Chandra Department of Electrical and Computer Engineering, University of Texas at Austin, 2501 Speedway, Austin, TX 78712, USA\\[15pt]
\affil{2} & Department of Molecular Biosciences, University of Texas at Austin, 2415 Speedway, Austin, TX 78712, USA\\[15pt]
\affil{3} & Mouse Genetic Engineering Facility, Center for Biomedical Research Support, University of Texas at Austin, 2701 Speedway, Austin, TX 78712, USA
\end{tabular}

\end{minipage}%
}
}

\vspace{11.5bp}
\noindent *\textbf{Corresponding Author}: shwetadwip.chowdhury@utexas.edu\par

\section*{Abstract}
In optical diffraction tomography (ODT), a sample's three-dimensional (3D) refractive-index (RI) distribution is often reconstructed from angular scattering measurements. Consequently, the volumetric frame-rate of the reconstructed 3D RI distribution is fundamentally limited by the time needed to acquire the complete measurement set. This limitation is especially problematic for conventional sequential angled-plane-wave illumination, where hundreds of measurements are often required to reconstruct the 3D RI of thick and heterogeneous samples. Here, we address this limitation by developing a \textit{multiplexed} angled-illumination framework for inverse-scattering. We combine a fully programmable illumination system capable of simultaneously projecting multiple angled plane waves with a computational algorithm based on multi-slice beam-propagation that directly reconstructs 3D RI distributions from multiplexed scattering measurements. We investigate several multiplexing strategies and identify a close-neighbor grouping configuration that enables up to an eightfold reduction in the number of measurements while maintaining reconstruction quality comparable to traditional sequential acquisition. Together, these results represent an important step toward increasing the volumetric frame-rates achievable for 3D RI imaging in multiple-scattering samples.


\section{Introduction}
Refractive index (RI) is an intrinsic optical property of biological samples and provides a powerful label-free source of quantitative morphological contrast \cite{Liu:16}. Optical diffraction tomography (ODT) comprises a set of computational inverse-scattering techniques for reconstructing a sample's 3D RI from optical scattering measurements \cite{Kim:16}. Early ODT efforts largely focused on \textit{thin}, weakly scattering specimens, such as monolayer cell distributions \cite{Yoon:15,Sandoz:2019}. In such cases, weak-scattering approximations (e.g., first Born or Rytov) \cite{wolf:1969,Devaney:1981,Sung:09} linearized the relationship between 3D RI and scattering measurements, enabling efficient and analytical RI reconstruction.

However, thicker, multicellular samples typically contain greater RI heterogeneity, which gives rise to pronounced \textit{multiple-scattering}. In such cases, weak-scattering approximations are invalid. Imaging these specimens therefore requires more advanced inverse-scattering approaches that explicitly account for multiple scattering effects. These methods are commonly formulated as optimization-based inverse problems, where volumetric RI distributions are iteratively refined to minimize discrepancies between experimental scattering measurements and predictions from a physics-based scattering model. A variety of scattering models have been successfully incorporated into such frameworks, including beam propagation \cite{Kamilov:2016,Chowdhury:2019,Chen:2020,Zhu:2022}, modified Born series \cite{Lee:2022}, Lippmann–Schwinger equation \cite{Soubies:2017}, etc. 

Importantly, reconstructing \textit{three-dimensional} RI distribution from \textit{two-dimensional} measurements is an ill-posed problem. Thus, to constrain this inverse problem and robustly reconstruct RI, it is critical to acquire a set of measurements containing a sufficient diversity of sample-specific information (i.e., measurement diversity). Popular methods to introduce such diversity include illuminating the sample with multiple incident angles \cite{Kamilov:2016,Chowdhury:2019,Chen:2020,Zhu:2022}, rotating the sample through different orientations \cite{Moser:2025}, or recording measurements at various sample-defocus focal planes \cite{Tian:2015}. Importantly, most reconstruction pipelines assume that sample dynamics are negligible throughout the full data-collection process. As a result, the achievable \textit{volumetric} frame rate for time-lapse RI imaging is fundamentally limited by the total time required to collect the complete measurement set. This presents a major bottleneck, as collecting the number of measurements needed for accurate 3D RI reconstruction often can take several seconds. During this acquisition window, even modest sample motion can introduce reconstruction artifacts, degrading both the accuracy and fidelity of the recovered RI distribution. Moreover, for increasingly complex samples, the number of measurements required for robust reconstruction typically grows, further compounding this limitation.
 
An obvious strategy to address this challenge is to shorten the acquisition time by using hardware elements that can rapidly introduce measurement diversity. For example, plane-wave illumination can be angle-scanned at kilohertz (kHz)-scale speeds using galvo-mirrors \cite{Kim:2013}, LED arrays \cite{Ling:2018,Li:2019,Zhu:2022}, spatial light modulators (SLM) \cite{Park:2020}, and digital micromirror devices (DMD) \cite{Lee:2017,Jin:2018,Yang:2024}. However, the practical acquisition rates of such systems are typically limited by camera signal-to-noise ratio (SNR) and sensor frame rate, which often cannot keep pace with kilohertz-scale illumination scanning. This can be especially problematic because reconstructing a sample’s 3D RI often requires hundreds of measurements \cite{Sung:09}. 

A natural question that follows is whether volumetric RI can be robustly reconstructed using substantially fewer measurements. For example, Li \textit{et al.} \cite{Li:2019} demonstrated that reducing the number of illumination angles to as few as ten can enable \textit{volumetric} frame-rates of \textasciitilde 10 Hz. However, this experimental demonstration was restricted to weakly-scattering samples. Extending such an aggressive measurement-reduction strategy to more complex, multiple-scattering specimens would further exacerbate the ill-posedness of the inverse problem and result in severely degraded RI reconstructions. A natural next step, therefore, is to explore whether the full set of illumination angles can instead be multiplexed in different combinations into individual measurements. If successful, this approach would reduce the total number of acquired measurements but also theoretically preserve the aggregate information content of sequential angular illumination, albeit encoded in a mixed form within each measurement.

This concept has recently gained attention and requires both (1) a hardware system capable of generating multiplexed illuminations, as well as (2) an inverse-scattering framework capable of reconstructing 3D RI from such multiplexed measurements. For example, LED arrays have recently been used to illuminate samples with multiplexed combinations of illumination angles. This strategy was demonstrated by  Zhu \textit{et al.} \cite{Zhu:2022} and Sun \textit{et al.} \cite{Sun:2022}, who in parallel developed inverse-scattering frameworks based on variations of the beam-propagation method (BPM) to reconstruct 3D RI from multiplexed measurements. However, the use of LEDs introduced \textit{partially coherent} illumination, leading to a fundamental model mismatch with BPM, which assumes \textit{fully coherent} illumination. This mismatch degrades contrast in the reconstructed 3D RI distribution. Although higher spatial coherence can be achieved by increasing the distance between the LED array and the sample, doing so reduces illumination power at the sample, thereby lowering the SNR of the RI reconstruction and/or requiring longer camera integration times, which ultimately increases the overall acquisition time.

To overcome the limited optical power and partial coherence of LED-based multiplexed illumination, recent works have instead employed fully coherent laser illumination together with digital micromirror devices (DMDs) to achieve high-speed angle multiplexing. He \textit{et al.}~\cite{He:2020} synchronized two DMDs to generate superimposed interferograms while suppressing higher diffraction orders, enabling four illumination angles to be encoded into a single exposure. The individual angular measurements were recovered through Fourier-domain spectral filtering of the interferogram, allowing volumetric imaging rates of up to 600 volumes/s. Building on this concept, Brown \textit{et al.}~\cite{Brown:2025} developed Fourier synthesis optical diffraction tomography (FS-ODT), in which a DMD simultaneously projects tens to hundreds of illumination angles using independently programmed carrier frequencies, enabling kilohertz-scale volumetric imaging of three-dimensional diffusion dynamics. However, both approaches rely on Fourier-domain filtering to decouple the multiplexed measurements before reconstruction. As scattering strength increases, the object's Fourier spectrum broadens, causing overlap between multiplexed components and making this decoupling increasingly unreliable. Consequently, these methods are difficult to extend to multiple-scattering samples. Furthermore, although coherent laser illumination overcomes the coherence limitations of LED arrays, it introduces a different challenge. Simultaneously multiplexed illumination beams interfere with one another to produce high-contrast fringe patterns that are unrelated to the sample. As the number of multiplexed angles increases, these illumination-induced fringes occupy an increasing fraction of the camera's dynamic range, reducing the detectability of the weaker sample-induced scattering modulations that encode the object's structure. Consequently, coherent cross-talk between illumination beams limits the amount of sample-specific information that can be recovered, ultimately degrading reconstruction quality.

To address these problems, we previously developed an ODT imaging system that used an illumination module comprised of a DMD and microlens array (MLA) to provide  fully programmable and rapidly switchable control of illumination angles \cite{Yang:2024}. Compared to LED arrays, this module enabled independent generation of each illumination angle while also maintaining coherence of each illumination beam \textit{without} sacrificing SNR. Compared to prior approaches that also used DMDs to rapidly switch illumination angles, our system generated illumination angles cleanly and did not require additional spatial filtering elements (e.g., an iris or secondary DMD) to suppress spurious diffraction orders. This capability is particularly critical for angle multiplexing, where the difficulty of blocking unwanted diffraction orders increases substantially as more multiplexed beams are generated from a single DMD pattern. Finally, our system demonstrated robust and high-contrast 3D RI reconstruction in a 24 hours-post-fertilization (hpf) zebrafish embryo, providing a compelling example of RI imaging in a real-world, strongly scattering biological sample. Notably, these results were acquired using sequential angle scanning, \textit{without} exploiting the system’s ability to perform multiplexed illumination.

In this work, we demonstrate multiplexed-angle illumination and 3D RI reconstruction in a multiple-scattering sample. To achieve this, we extend our previously developed inverse-scattering framework \cite{Chowdhury:2019} to reconstruct 3D RI distributions from scattering measurements acquired under multiplexed illumination. In parallel, we modify our prior imaging system to provide tunable spatial coherence, ensuring that each illumination beam is individually coherent but mutually incoherent with the others. This suppresses cross-beam interference that would otherwise introduce non-sample-specific artifacts that misdirect the inverse solver, while also avoiding the low-coherence model mismatch that would reduce contrast in the reconstructed RI.

Compared to prior efforts that have also explored multiplexed illumination for 3D RI reconstruction \cite{Zhu:2022,Sun:2022,He:2020,Ge:2022,Brown:2025}, our approach enables, to our knowledge, the first RI reconstructions of real-world multiple-scattering samples from multiplexed measurements \textit{without} the contrast degradation associated with partially coherent LED illumination as well as artifacts due to cross-beam interference. Furthermore, we show that the reconstruction quality depends strongly on the choice of multiplexing strategy. Of the four heuristic strategies we evaluated, close-neighbor grouping provided the best performance, supporting multiplexing factors of up to eight (an eightfold reduction in acquisition time) while maintaining image quality comparable to non-multiplexed imaging.

\section{Theory}
We recently developed an inverse-scattering framework based on multi-slice beam propagation (MSBP) \cite{Chowdhury:2019} for reconstructing the 3D RI of multiple-scattering samples from amplitude-only angular scattering measurements. This framework assumes that each measurement is acquired under a single plane-wave illumination angle, which we refer to as \textit{sequential illumination} throughout this paper. In this work, we will extend the framework to reconstruct 3D RI from \textit{angle-multiplexed} measurements. 

\subsection{Forward model}
We first review the MSBP framework for 3D RI reconstruction in multiple-scattering samples. As illustrated in \textbf{Figure~\ref{fig.1}} below, the sample is represented by its 3D RI distribution, $n(\vec{\mathbf{r}}_{\mathrm{3D}})$, and discretized into $N$ infinitesimally thin axial layers separated by a distance $\Delta z$. Multiple scattering is modeled by modulating the optical field incoming to a sample layer by that layer's RI. This modulated field then propagates to the next sample layer. Multiple-scattering effects are accumulated as the field propagates layer-by-layer through the sample.

The $k$-th sample layer is described by its 2D RI distribution, $n_k(\vec{\mathbf{r}})$, where $\vec{\mathbf{r}}$ denotes the lateral spatial coordinate. Let $E_{k-1}(\vec{\mathbf{r}})$ and $E_k(\vec{\mathbf{r}})$ denote the outgoing fields from the $(k-1)$-th and $k$-th layer, respectively. This layer-to-layer propagation process can be modeled as:

\begin{equation}
E_k(\vec{\mathbf{r}})
=
t_k(\vec{\mathbf{r}}) \cdot (h_{\Delta z} * E_{k-1})(\vec{\mathbf{r}}) ,
\label{eq01} \end{equation} 

\noindent where $t_k(\vec{\mathbf{r}})$ denotes the complex transmittance of the sample's $k$-th layer and is given by:

\begin{equation}
t_k(\vec{\mathbf{r}})
=
\exp\left[j\frac{2\pi}{\lambda}\Delta z\left(n_k(\vec{\mathbf{r}})-n_0\right)\right] .
\label{eq02}
\end{equation} 

\begin{figure}[t]
\centering
\includegraphics[width=13cm]{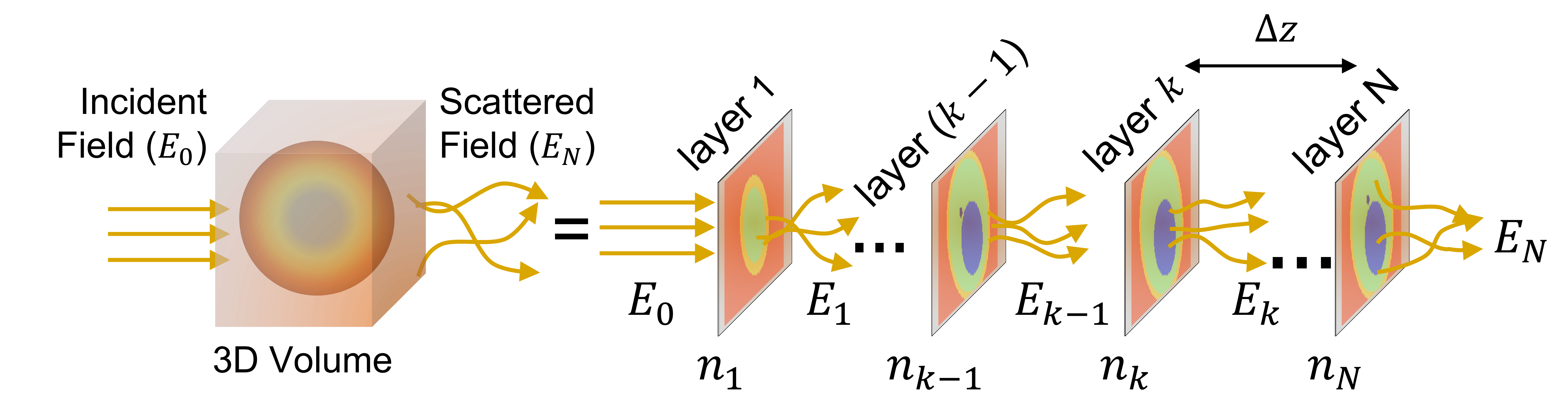}
\caption{Multi-slice beam-propagation (MSBP) forward model. The 3D sample is discretized into a sequence of 2D RI layers. Multiple scattering is modeled by alternately modulating and propagating an optical field through the sample layer-by-layer.}
\label{fig.1}
\end{figure}

\noindent Here, $\lambda$ is the illumination wavelength and $n_0$ is the RI of the medium surrounding the sample. The kernel $h_{\Delta z}(\vec{\mathbf{r}})$ in Eq. \ref{eq01} denotes free-space propagation over a distance $\Delta z$, while '$*$' represents convolution. In practice, this propagation operation is implemented using the angular spectrum method in the Fourier domain \cite{Goodman:2005}.

Under \textit{sequential} illumination, the $\ell$-th scattering measurement is acquired by illuminating the sample with a single angled plane wave,

\begin{equation}
E_0^{(\ell)}(\vec{\mathbf{r}})
=
\exp\left(j\vec{\mathbf{k}}_0^{(\ell)}\cdot\vec{\mathbf{r}}\right),
\end{equation}

\noindent where $\vec{\mathbf{k}}_0^{(\ell)}$ is the wave vector corresponding to the $\ell$-th illumination angle. This incident field is propagated through the sample by repeatedly applying Eq.~\ref{eq01} to each layer, yielding the exit field $E_N^{(\ell)}(\vec{\mathbf{r}})$ after traversing an $N$-layer sample. This field is subsequently relayed through an optical imaging system to the camera detector, which records the field's intensity. Thus, the MSBP forward model that describes the $\ell$-th measurement under \textit{sequential} illumination can be written as:

\begin{equation}
\mathcal{G}_{\textrm{seq}}^{(\ell)}\left\{n(\vec{\mathbf{r}}_{\mathrm{3D}})\right\} = \left| \left(h_{-\hat{z}} * E_N^{(\ell)}\right)(\vec{\mathbf{r}} )\right|^2,
\label{eq04}
\end{equation}

\noindent where $h_{-\hat{z}}$ denotes propagation of the field exiting the sample back towards the imaging focal plane within the sample volume, while also incorporating the diffraction-limited point spread function imposed by the finite numerical aperture (NA) of the imaging system. When the focal plane is centered within the object, $\hat{z}=N\Delta z/2$.

With \textit{multiplexed} illumination, each measurement is acquired by simultaneously illuminating the sample with a \textit{group} of angled plane waves. We refer to the $\ell$-th group of illumination angles as the $\ell$-th illumination field incident to the sample. We use the index $m$ to denote the individual plane waves comprising this incident field. In the case when the plane waves are mutually \textit{incoherent}, the measured intensity is simply the sum of the scattered intensities that would have been produced by each illumination angle independently. The forward model describing the $\ell$-th \textit{multiplexed} measurement is therefore:

\begin{equation}
\mathcal{G}_{\textrm{mult}}^{(\ell)}\left\{n(\vec{\mathbf{r}}_{\mathrm{3D}})\right\} = \sum_{m=1}^M{\left| \left(h_{-\hat{z}} * E_N^{(\ell,m)} \right)(\vec{\mathbf{r}})\right|^2},
\label{eq05} \end{equation} 

\noindent where $M$ is the number of angles per illumination group and $E_N^{(\ell,m)}$ denotes the exit field produced by the $m$-th illumination angle within the $\ell$-th illumination group.

The parameter $M$ controls the degree of angle multiplexing. When $M=1$, Eq.~\ref{eq05} reduces to the sequential forward model in Eq.~\ref{eq04}. Increasing $M$ reduces the number of measurements required to sample all illumination angles, thereby increasing acquisition speed. However, it also multiplexes more angular information into each measurement, making the inverse problem increasingly ill posed. This tradeoff is investigated in following sections.

Importantly, if the plane waves within each multiplexing group were mutually \textit{coherent}, their scattered fields would interfere before intensity detection. In this case, rather than applying  the magnitude-squared operation to each individual field \textit{before} summation, as in Eq. \ref{eq05}, the magnitude-squared would be taken \textit{after} the individual fields were summed, yielding $\left| \sum_{m=1}^M{ \left(h_{-\hat{z}} * E_N^{(\ell,m)} \right)(\vec{\mathbf{r}})}\right|^2$. The resulting cross-interference terms will thus introduce strong non-sample-specific fringes into the measured intensity, as discussed later. 


\subsection{Inverse model}
Given a set of intensity measurements, our goal is to reconstruct the sample's 3D RI distribution. This constitutes the \textit{inverse-scattering problem}. We formulate this inverse problem as the least-squares optimization that iteratively searches for a solution to the sample’s 3D RI that minimizes the difference between experimental measurements and model predictions across all $L$ measurements:

\begin{equation}
\begin{aligned}
\hat{n}(\boldsymbol{r}_{\mathrm{3D}})
= \arg\min_{n(\vec{\mathbf{r}}_{\mathrm{3D}})}
&\sum_{\ell=1}^{L} \Bigg\| \sqrt{I^{(\ell)}(\vec{\mathbf{r}})}- \sqrt{\mathcal{G}^{(\ell)}\left\{n(\vec{\mathbf{r}}_{\mathrm{3D}})\right\}}
\Bigg\|_{\textrm{L2}}^{2}
\\
&+ \lambda_{\mathrm{TV}} \cdot \mathrm{TV}\{n(\vec{\mathbf{r}}_{\mathrm{3D}})\} .
\end{aligned}
\label{eq06}
\end{equation}

\noindent Here, $I^{(\ell)}(\vec{\mathbf{r}})$ denotes the measured intensity corresponding to the $\ell$-th illumination pattern, $\mathcal{G}^{(\ell)}$ denotes the corresponding forward-model prediction (based on either sequential or multiplexed illumination), and $\lambda_{\mathrm{TV}}$ controls the strength of the 3D total variation (TV) regularization. The TV prior is implemented using a proximal operator and improves robustness to measurement noise, poor conditioning, and missing-cone artifacts.

The inverse formulation in Eq.~\ref{eq06} follows a similar optimization framework as prior works. The primary difference lies in the forward operator, where $\mathcal{G}^{(\ell)}(\vec{\mathbf{r}}_{\mathrm{3D}})$ corresponds to either the sequential model in Eq.~\ref{eq04} or the multiplexed model in Eq.~\ref{eq05}, depending on the illumination strategy. Specific details about the gradient derivation and implementation strategy for the inverse solver can be found in \textbf{Supplementary Information Notes 1} and \textbf{2}.

\begin{figure}[b!]
\centering
\includegraphics[width=11cm]{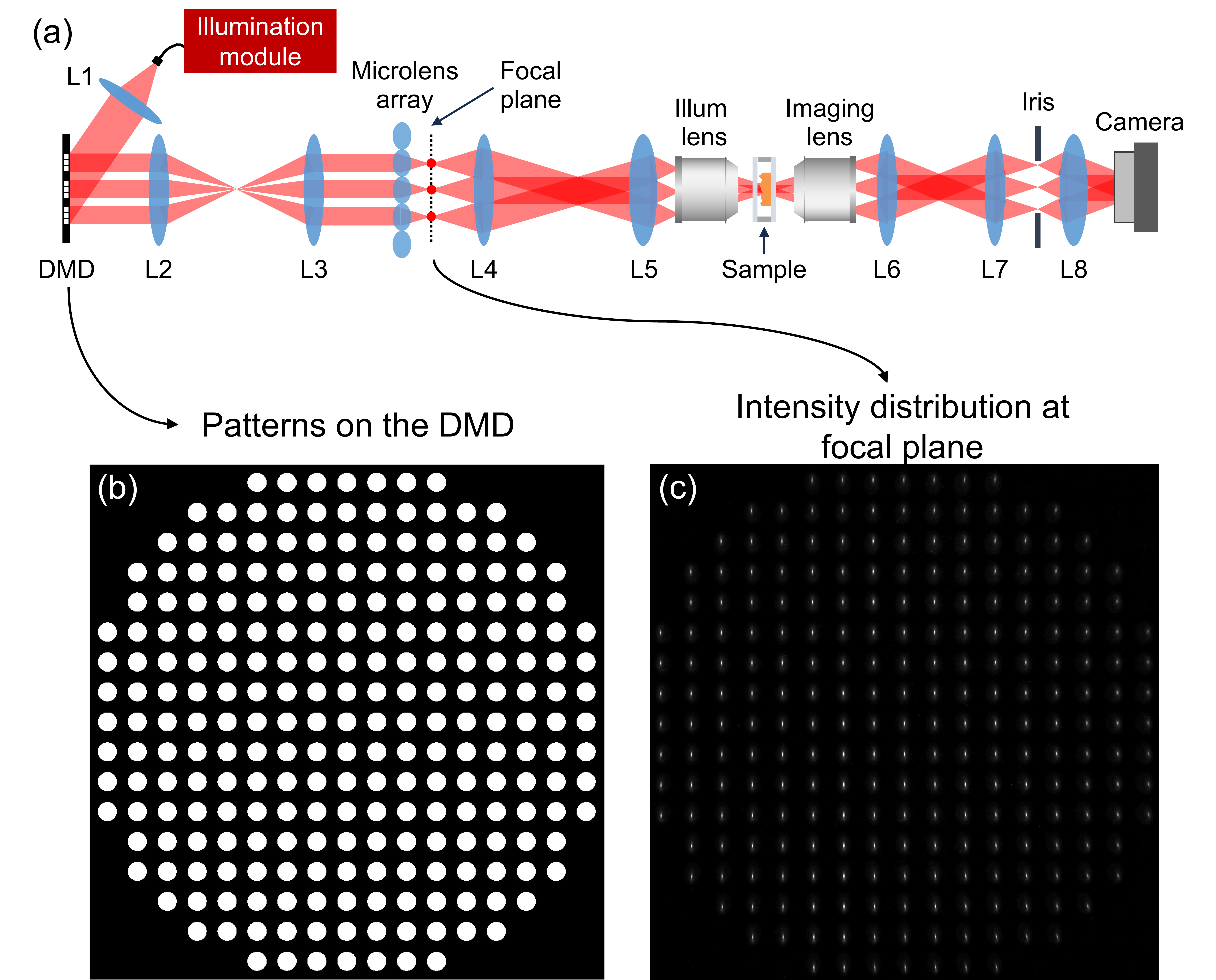}
\caption{(a) Optical imaging system incorporating the DMD-MLA angle-scanning module. (b) DMD pattern with all microlenses activated, where each circular patch illuminates a single microlens. (c) Corresponding array of focal spots at the focal plane, where each focal spot generates an angled plane wave that illuminates the sample.}
\label{fig.2}
\end{figure} 

\section{Methods}
\subsection{Optical system}
The optical system used to acquire angular scattering measurements (see \textbf{Figure~\ref{fig.2}(a)}) was adapted from our previous work \cite{Yang:2024} and employs a digital micromirror device (DMD, Vialux, V-6501) together with a microlens array (MLA, Focuslight, ZLA000481) to generate rapidly switchable illumination angles. Light from an illumination module (described later) is collimated before being directed to the DMD. The DMD is then imaged onto the MLA through a 4$f$ relay (L2: Thorlabs, AC508-150-A-ML $\rightarrow$ L3: Thorlabs, AC508-200-A-ML), such that circular patches of DMD pixels (see \textbf{Figure~\ref{fig.2}(b,c)}) illuminate individual microlenses. Each microlens generates a focal spot that is imaged through another 4$f$ relay (L4: Edmund Optics, 75 mm diameter Achromatic Lens, f=150 mm $\rightarrow$ L5: Edmund Optics, 75 mm diameter Achromatic Lens, f=100 mm) to the back focal plane of the illumination objective (Olympus, UPLFLN40X). This objective lens transforms each focal spot into an angled plane wave incident to the sample. By activating individual or combinations of the circular DMD patches, the system can generate either individual angled plane waves for sequential acquisition or combinations of angled plane waves for multiplexed illumination. 

A second identical objective together with its tube lens (L6: Thorlabs, AC508-150-A-ML) collects the light scattered through the sample, which is relayed to a monochrome camera through the last 4$f$ imaging system (L7: Thorlabs, AC508-100-A-ML $\rightarrow$ L8: Thorlabs, AC508-100-A-ML). An adjustable iris is placed at the Fourier plane of this 4$f$ system to reduce the effective imaging NA to approximately 0.67, which we found empirically minimized aberrations while maintaining high image quality. Given our imaging wavelength of $\lambda = 638$ nm, this corresponded to a lateral and axial resolution of $\lambda/2\mathrm{NA} = 476$ nm and $2\lambda/\mathrm{NA}^2 = 2.84$ $\text{\textmu m}$, respectively \cite{Dorband:2005}. 

A key advantage of the DMD-MLA illumination module is that each illumination angle is generated independently, enabling arbitrary multiplexed illumination patterns. For the multiplexed forward model described in Eq. \ref{eq05}, each illumination beam must remain individually coherent while different illumination angles be mutually incoherent. Under this condition, each beam propagates coherently through the sample while the measured intensity is simply the sum of the scattered intensities produced by the individual illumination angles. The resulting measurements therefore directly match the multiplexed MSBP forward model in Eq. \ref{eq05}, thus avoiding the partial-coherence and spectral-overlap limitations of prior multiplexed-ODT methods \cite{Zhu:2022, Sun:2022, He:2020,Brown:2025}. The illumination module used to realize these coherence properties is described next.

\subsection{Illumination module with tunable coherence}
In our previous work introducing the DMD-MLA system \cite{Yang:2024}, we used laser illumination to provide full spatial coherence, which works well for sequential MSBP-based 3D RI reconstruction. However, simultaneous illumination with multiple coherent angles introduces cross-beam interference that can dominate the recorded intensity without encoding sample-specific information. This can misdirect the inverse solver and degrade RI reconstruction, as also observed in prior laser-based multiplexed ODT approaches~\cite{He:2020,Brown:2025}.

To avoid these artifacts, we developed a tunable-coherence illumination module that provided sufficient spatial coherence within each individual beam but low mutual coherence between different illumination angles. To achieve this, the illumination module combines a rotating ground-glass diffuser with a vibrating multimode fiber to reduce the spatial coherence from a laser source. The laser is first collimated and focused onto a rotating diffuser positioned near a Fourier plane. The rotating diffuser introduces time-varying phase delays that reduce the spatial coherence of the time-averaged illumination \cite{Kuratomi:2010,Stangner:2017}. The scattered light is subsequently coupled into a multimode fiber, where modal scrambling together with fiber vibration provides additional temporal averaging and speckle suppression \cite{Mehta:2012}. The output of the illumination module is then coupled into the DMD-MLA imaging system. 

Notably, the coherence of the output illumination depends on several factors, including the diffuser grit size, the diffuser's position relative to the Fourier plane, and the core diameter of the multimode fiber. These parameters were empirically optimized to provide sufficient coherence for each illumination beam while maintaining mutual incoherence between different illumination angles. The optimal balance depends on the characteristics of the DMD-MLA system, specifically the size and spacing of the circular DMD patches used to generate the illumination angles. Specific details on this illumination module's optical implementation are provided in the \textbf{Supplementary Information Note 3}. 

\subsection{Multiplexing configuration design}
\begin{figure*}[!t]
\centering
\includegraphics[width=15cm]{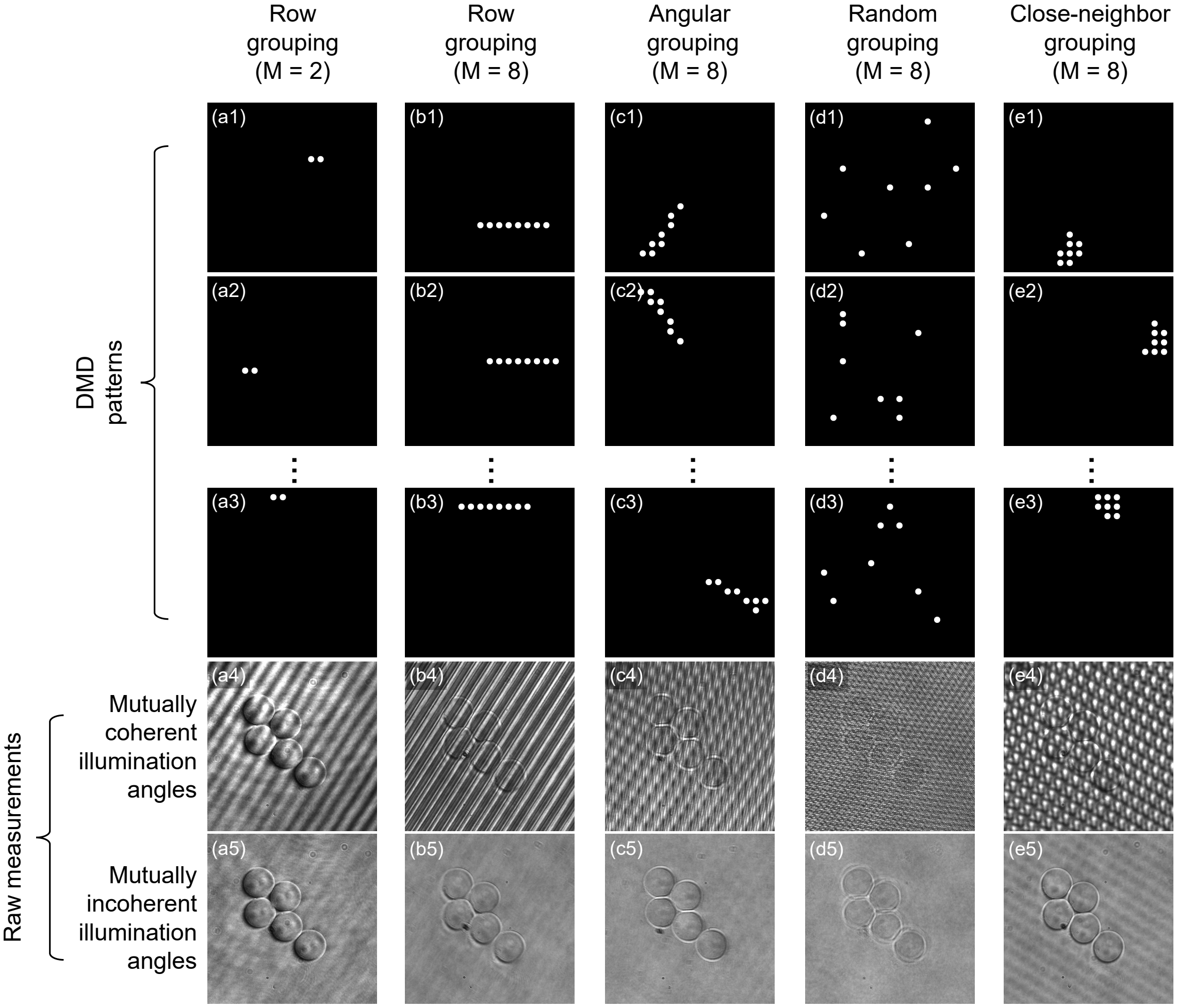}
\caption{Different multiplexed illumination strategies and corresponding intensity measurements. The first three rows show representative DMD patterns, where each circular patch corresponds to one angled plane wave. (a1--a3) Row grouping with $M=2$. (b1--b3) Row grouping with $M=8$. (c1--c3) Angular grouping with $M=8$. (d1--d3) Random grouping with $M=8$. (e1--e3) Close-neighbor grouping with $M=8$. The bottom two rows show the corresponding intensity measurements of PMMA microspheres. (a4--e4) Measurements acquired under mutually coherent laser illumination, exhibiting strong interference fringes that occlude sample-specific features. (a5--e5) Measurements acquired with the tunable-coherence illumination module, where illumination angles are mutually incoherent, suppressing interference fringes while preserving coherent propagation within each illumination beam. Sample features are easily visible within the measurements.}
\label{fig.3}
\end{figure*}

When illuminating the sample with multiple angles simultaneously, we found that the choice of which angles are multiplexed into each measurement can substantially influence reconstruction quality. Accordingly, we investigate in this work the 3D RI reconstruction performance of four heuristic multiplexing strategies: (1) \textit{row grouping}, where illumination angles within the same row of the Fourier plane are grouped together; (2) \textit{angular grouping}, where angles with similar orientations are grouped together; (3) \textit{random grouping}, where illumination angles are assigned randomly to each group; and (4) \textit{close-neighbor grouping}, where spatially adjacent angles in the Fourier plane are multiplexed together.

Representative DMD patterns for each multiplexing strategy are shown in \textbf{Figure~\ref{fig.3}(a1-a3, b1-b3, c1-c3, d1-d3, e1-e3)}. A multiplexing factor of $M=2$ is shown for the row-grouping configuration, while a multiplexing factor of $M=8$ is shown for all four multiplexing strategies. To validate the tunable-coherence illumination module, we compare measurements acquired using the coherent laser source alone with those obtained using the partially coherent illumination module. Under fully coherent laser illumination, multiplexed plane waves interfere to produce high-contrast fringes across the field of view (\textbf{Figure~\ref{fig.3}(a4, b4, c4, d4, e4)}). Recall from earlier that these high-contrast fringes do not contain any sample-specific information.

In contrast, when the tunable-coherence illumination module is used, each illumination beam remains individually coherent while different illumination angles become mutually incoherent. Consequently, the cross-beam interference fringes are dramatically reduced though each illumination beam remains individually coherent (\textbf{Figure~\ref{fig.3}(a5, b5, c5, d5, e5)}). Thus, sample-specific features can be clearly visualized even with multiplexed-illumination, enabling robust 3D RI reconstruction. In \textbf{Supplementary Information Note 4}, we compare the reconstruction results of a 24 hpf zebrafish embryo using illumination from a fully coherent laser versus the tunable-coherence module. As expected, results demonstrated that coherent illumination introduces severe artifacts, while mutually incoherent illumination enables high reconstruction quality.

\section{Results}
\subsection{Quantitative verification}
To evaluate how the different multiplexing strategies affect 3D RI reconstruction accuracy, we imaged a calibration PMMA microsphere with a diameter of $20$ $\text{\textmu m}$ and RI of $n_{\mathrm{PMMA}}=1.4887$ at the wavelength of our light source. The microsphere was immersed in index-matching oil (Cargille Standard Series Liquids, Series A 1.4720) with RI $n_0=1.47$ at the wavelength of our light source, corresponding to an ideal RI contrast of $n_{\mathrm{PMMA}}-n_0 = 0.0187$. In practice, however, the finite NA of our DMD-MLA imaging system ($\mathrm{NA}=0.67$) limits the achievable quantitative accuracy because of the missing-cone problem associated with incomplete 3D spatial-frequency coverage. To establish the expected reconstruction target, we filtered the ideal microsphere RI distribution with the system's 3D optical transfer function. This yielded an expected RI contrast of $\Delta n_{\mathrm{GT}}=0.0116$, which serves as the quantitative ground truth for all subsequent comparisons.

\begin{figure*}[!t]
\centering
\includegraphics[width=16cm]{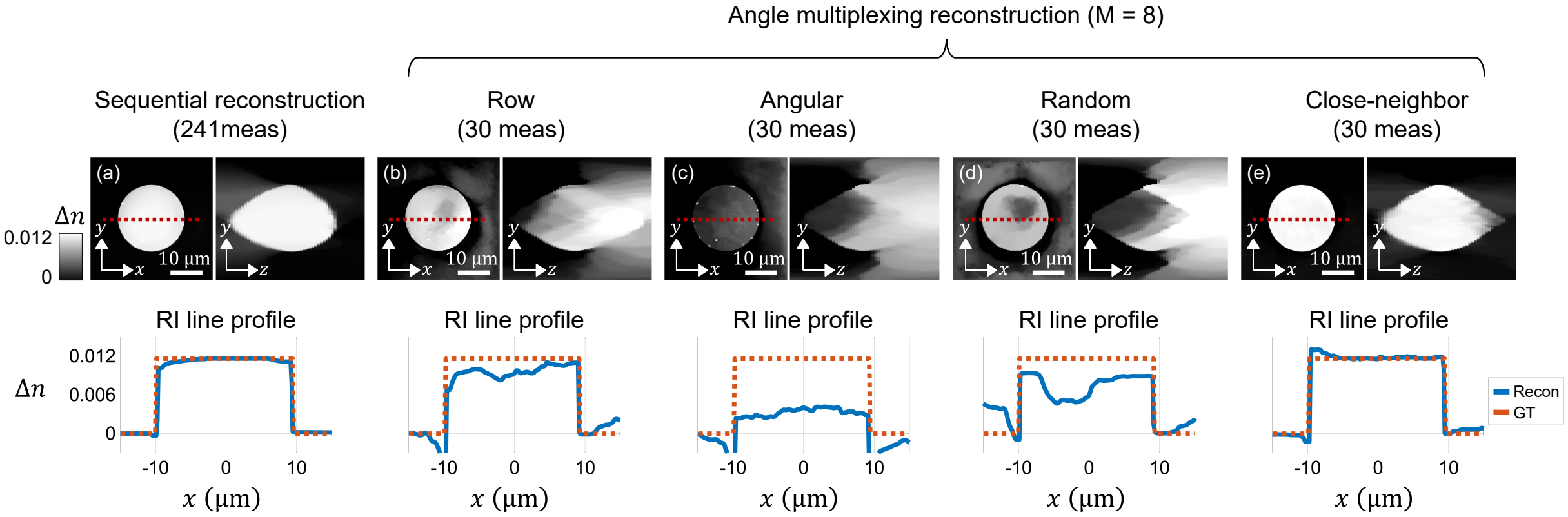}
\caption{PMMA microsphere reconstructions under different illumination configurations. (a) Sequential illumination using all 241 illumination angles. (b-e) Multiplexed illumination with multiplexing factor $M=8$, corresponding to 30 measurements. Multiplexing strategies are (b) row grouping, (c) angular grouping, (d) random grouping, and (e) close-neighbor grouping. Corresponding line profiles through the center of the microsphere are shown below.}
\label{fig.4}
\end{figure*}

\textbf{Figure~\ref{fig.4}} compares the reconstructed 3D RI-contrast distributions obtained using the different illumination strategies. \textbf{Figure~\ref{fig.4}(a)} shows the reconstruction obtained from sequential acquisition of all 241 illumination angles ($M=1$). The reconstructed microsphere exhibits a spatially uniform distribution and the expected spherical cross-section in the $xy$ plane together with the characteristic axially elongated profile in the $yz$ plane arising from the missing-cone problem. Importantly, the line profile through the center of the microsphere (red dashed line in the $xy$ view) closely matches the ground-truth profile, demonstrating that the sequential MSBP framework accurately recovers the sample's quantitative 3D RI, consistent with previous reports \cite{Yang:2024,Chowdhury:2019, Kamilov:2016}.

\textbf{Figure~\ref{fig.4}(b-e)} compare the reconstructions obtained using the four multiplexing strategies introduced earlier in \textbf{Figure~\ref{fig.3}} with a multiplexing factor of $M=8$. The row, angular, and random grouping strategies all produce substantial reconstruction artifacts, including severe RI underestimation and pronounced lateral and axial nonuniformities. In contrast, the close-neighbor grouping strategy was observed to preserve both the qualitative morphology and quantitative RI accuracy of the microsphere. These results suggest that grouping neighboring illumination angles enables robust recovery of the multiplexed angular information, allowing an eightfold reduction in the number of measurements while maintaining accurate 3D RI reconstruction. We use this close-neighbor grouping strategy for the subsequent multiplexed imaging experiment on more complex multiple-scattering samples.

\subsection{Biological samples}
With the close-neighbor grouping strategy identified above, we next investigated how increasing the multiplexing factor affects 3D RI reconstruction in a multiple-scattering biological sample. A $70~\text{\textmu m}$-thick tail-region of a 24  hpf zebrafish embryo and a $50~\text{\textmu m}$-thick mouse kidney tissue section were imaged using multiplexing factors of $M=1, 4, 6,$ and $8$ (\textbf{Figure~\ref{fig.5}}). The sample preparation procedures are described in \textbf{Supplementary Information Note 5}. As before, $M=1$ corresponds to conventional sequential acquisition using all 241 illumination angles and therefore serves as the highest-quality reference reconstruction (\textbf{Figure~\ref{fig.5}(a1,e1)}). The notochord and spinal-cord structures in the zebrafish embryo as well as tubular, arteriole, and corpuscle structures in the kidney slice are clearly resolved throughout the reconstructed volumes, demonstrating the ability of sequential illumination to produce high-contrast tomographic reconstructions.

As the multiplexing factor increases, reconstruction quality gradually degrades across the fields of view in both the zebrafish embryo and mouse kidney tissue section. This degradation is primarily manifested as slowly varying, patch-like artifacts of low contrast that become increasingly apparent at higher multiplexing factors, as can be easily seen in \textbf{Figure~\ref{fig.5}(d1,h1)}. Interestingly, the degradation occurs predominantly at large spatial scales. The zoomed-in regions in both samples indicated by pink and yellow rectangles (see \textbf{Figure~\ref{fig.5}(a2,a3,e2,e3)}, \textbf{~\ref{fig.5}(b2,b3,f2,f3)}, \textbf{~\ref{fig.5}(c2,c3,g2,g3)}, and \textbf{\ref{fig.5}(d2,d3,h2,h3))} show that most fine structural features remain well preserved even at the highest multiplexing factors. These results highlight a practical tradeoff between acquisition speed and reconstruction fidelity. Applications that prioritize imaging local cellular morphology may tolerate substantially higher multiplexing factors, thus benefiting from significantly reduced acquisition times.

\begin{figure*}[!b]
\centering
\includegraphics[width=16.5cm]{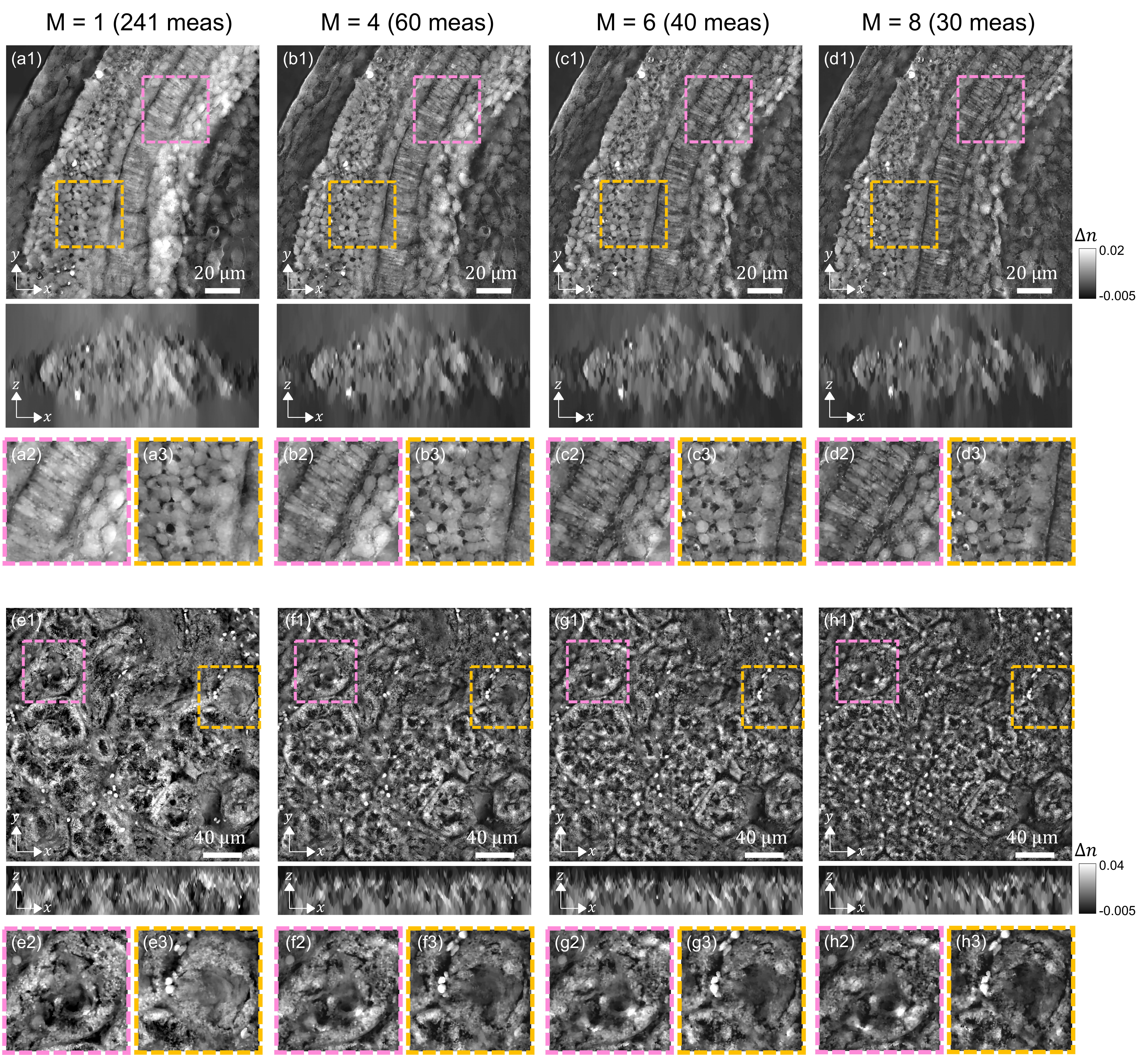}
\caption{Three-dimensional RI reconstructions of a 24 hpf zebrafish embryo and a mouse kidney tissue section under different multiplexing factors. (a1–d1) Reconstructed lateral and axial slices of the zebrafish embryo with M = 1 (241 measurements), M = 4 (60 measurements), M = 6 (40 measurements), and M = 8 (30 measurements), respectively. (a2–d3) Magnified views of the corresponding regions marked by dashed boxes. (e1–h1) Reconstructed lateral and axial slices of the mouse kidney tissue under the same multiplexing factors. (e2–h3) Corresponding magnified views of the selected regions.}
\label{fig.5}
\end{figure*}

Reconstructions obtained from quasi-synthetic multiplexed measurements generated from the sequential dataset showed good agreement with the corresponding experimental reconstructions for $M=4,6,$ and $8$ (\textbf{Supplementary Information Note 6}). Extending these simulations to higher multiplexing factors ($M=10$ and $12$) revealed progressively stronger reconstruction degradation, further illustrating the trade-off between acquisition speed and reconstruction fidelity.

Notably, the image performance observed here is specific to the close-neighbor grouping strategy. Since the illumination angles within each multiplexed measurement are highly clustered, a natural question is whether similar results could be obtained by simply acquiring a single illumination angle from each group instead of multiplexing all angles together. To test this hypothesis, we reconstructed the sample using sequential acquisition of only one representative illumination angle per group, thereby matching the same total number of measurements as the $M=8$ multiplexed acquisition. As described in \textbf{Supplementary Information Note 7 Figure S4}, the resulting reconstruction exhibited severe degradation, demonstrating that the improved performance is not simply due to sparse angular sampling. Rather, the additional illumination angles contained within each multiplexed measurement provide information that is exploited by the multiplexed reconstruction. 

Finally, we also evaluated the other multiplexing strategies introduced in \textbf{Figure~\ref{fig.3}}, and the results are also shown in\textbf{ Supplementary Information Note 7 Figure S5}. Consistent with the microsphere experiments, row-, angular-, and random- grouping all produced substantially stronger artifacts than close-neighbor grouping. Together, these results show that reconstruction quality depends not only on the number of measurements, but also on how the illumination angles are grouped within each multiplexed acquisition.

\section{Discussion and Conclusion}
In this work, we demonstrate multiplexed-angle illumination for high-contrast 3D RI reconstruction in multiple-scattering samples. We extend the MSBP inverse-scattering framework to accommodate multiplexed measurements and develop a tunable-coherence illumination module that preserves coherence within each illumination beam while rendering different illumination beams mutually incoherent. This enables multiplexed acquisition without cross-beam interference while also preserving the coherence of each plane-wave component (as required by the MSBP forward model). We further investigate how different angle-grouping strategies affect reconstruction quality and identify a close-neighbor grouping strategy that supports multiplexing factors of up to eight, yielding an eightfold reduction in acquisition time. For calibration microspheres, this strategy produced virtually no degradation in quantitative RI reconstruction despite the substantially reduced number of measurements. For the multiple-scattering zebrafish embryo and mouse kidney tissue samples, increasing the multiplexing factor introduced modest degradation at large spatial scales, but fine structural features were well preserved. Notably, simply reducing the number of individual illumination angles by the same factor resulted in severe reconstruction degradation. This highlights the importance of angle multiplexing as a means of encoding more scattering information into each measurement, enabling substantial reductions in acquisition time with dramatically less loss of reconstruction fidelity.

More broadly, these results reveal an important tradeoff between total acquisition speed and reconstruction fidelity in multiplexed inverse-scattering microscopy. Increasing the multiplexing factor reduces the number of measurements required to sample the available illumination angles, thereby accelerating data acquisition. However, it also increases the ill-posedness of the reconstruction problem. Our results suggest that this tradeoff is considerably more favorable than might be expected, as substantial acceleration can be achieved while preserving the majority of biologically relevant structural information. Consequently, the optimal multiplexing factor should ultimately be chosen based on the requirements of the application. For applications in which the highest quantitative accuracy is essential when reconstructing a multiple-scattering sample, lower multiplexing factors may be preferred. Conversely, when the primary objective is rapid volumetric imaging and preservation of overall tissue architecture or fine local morphology, higher multiplexing factors provide an effective means of substantially increasing imaging speed while maintaining sufficient reconstruction quality.

Finally, although the close-neighbor grouping strategy consistently outperformed the other multiplexing configurations considered in this work, we note that it was selected heuristically. Thus, it is unlikely to be the globally optimal multiplexed illumination strategy. A natural extension of this work would be to formulate the multiplexed illumination design itself as an optimization problem, jointly searching for illumination patterns and reconstruction strategies that maximize reconstruction quality for a fixed acquisition budget. Recent studies have demonstrated the promise of jointly optimizing the data-collection process and the computational reconstruction framework using physics-based learning frameworks \cite{Kellman:2019,Bahadir:2020,Cao:2022} and mutual-information-driven design \cite{kabuli2026designing,Pinkard:2024}. Incorporating similar computational strategies into multiplexed RI tomography could enable learned design of optimized illumination patterns that encode substantially more scattering information into each measurement. Such approaches may further reduce the number of required measurements while maintaining RI reconstruction fidelity. This is an increasingly important capability for imaging larger, thicker, and more strongly scattering biological specimens, where the complexity of the inverse-scattering problem and the corresponding acquisition burden grow rapidly.

\backmatter{Funding}{National Institutes of Health (NIH) (R35GM155424, R35DE029086); National Science Foundation (NSF) (2443910); Chan Zuckerberg Initiative (2023-321173)}
\backmatter{Acknowledgment}{We thank Jon Tamir as well as fellow lab members for insightful discussions on the topic. We also thank the Texas Advanced Computing Center (TACC) at UT Austin for providing computational resources that contributed to the research results reported within this paper. }
\backmatter{Disclosures}{The authors declare no conflicts of interest.}
\backmatter{Data availability}{Data underlying the results presented in this paper may be obtained from the authors upon reasonable request.}
\backmatter{Supplemental document}{See Supplement 1 for supporting content.}

\bibliographystyle{IEEEtran}
\bibliography{references}

\end{document}